\documentclass[5p,times,twocolumn,authoryear]{elsarticle}

\usepackage[T1]{fontenc}
\usepackage[utf8]{inputenc}
\usepackage{amsmath,amssymb,amsfonts,mathtools,bm}
\usepackage{amsthm}
\usepackage{graphicx}
\newcommand{\resultpanel}[2]{%
	\begin{minipage}[t]{.322\textwidth}\centering
		\parbox[c][27mm][c]{\linewidth}{\centering
			\includegraphics[trim=5bp 5bp 2bp 2bp,clip,width=\linewidth,height=27mm,keepaspectratio]{#1}}\par
		\small #2
\end{minipage}}
\usepackage{booktabs}
\usepackage{enumitem}
\usepackage{xcolor}
\usepackage{tikz}
\usetikzlibrary{arrows.meta,positioning,fit,calc,shapes.geometric,decorations.pathmorphing}

\usepackage{hyperref}

\usepackage[ruled,vlined]{algorithm2e}
\SetKwInput{KwInput}{Input}
\SetKwInput{KwOutput}{Output}
\DeclareMathOperator{\Tr}{Tr}
\theoremstyle{plain}
\newtheorem{lemma}{Lemma}
\newtheorem{proposition}{Proposition}
\newtheorem{corollary}{Corollary}
\newtheorem{thm}{Theorem}
\theoremstyle{definition}
\newtheorem{assumption}{Assumption}
\newtheorem{remark}{Remark}

\definecolor{revisionblue}{RGB}{0,75,160}
\newcommand{\rev}[1]{#1}
\newcommand{\auditrev}[1]{\cl{#1}}
\newenvironment{revision}{}{}
\newif\ifA\Afalse
\newcommand{\cl}[1]{\ifA\textcolor{blue}{#1}\else#1\fi}
\newcommand{\clr}[1]{\ifA\textcolor{red}{#1}\else#1\fi}
\definecolor{deeprevgreen}{RGB}{0,120,80}
\newcommand{\deeprev}[1]{\ifA\textcolor{deeprevgreen}{#1}\else#1\fi}
\newenvironment{deeprevision}{\begingroup\ifA\color{deeprevgreen}\fi}{\endgroup}
\definecolor{fablerev}{RGB}{200,90,0}
\newif\ifF\Ffalse
\newcommand{\fb}[1]{\ifF\textcolor{fablerev}{#1}\else#1\fi}
\newcommand{\cm}[1]{\ifF\textcolor{magenta}{#1}\else#1\fi}
\definecolor{tiestyle}{RGB}{120,40,180}
\newif\ifT\Tfalse
\newcommand{\ts}[1]{\ifT\textcolor{tiestyle}{#1}\else#1\fi}
\definecolor{tiestyleb}{RGB}{0,128,128}
\newcommand{\tb}[1]{\ifT\textcolor{tiestyleb}{#1}\else#1\fi}

\definecolor{hrev}{RGB}{150,75,0}
\newif\ifH\Hfalse
\newcommand{\h}[1]{\ifH\textcolor{hrev}{#1}\else#1\fi}
\definecolor{notrev}{RGB}{110,130,0}
\newif\ifN\Nfalse
\newcommand{\nt}[1]{\ifN\textcolor{notrev}{#1}\else#1\fi}
\definecolor{shortrev}{RGB}{0,90,200}
\newif\ifS\Sfalse
\newcommand{\sh}[1]{\ifS\textcolor{shortrev}{#1}\else#1\fi}

\journal{IFAC Journal of Systems and Control}

\begin{document}
	\begin{frontmatter}
		
		\title{Bayesian MPC for Two-Qubit Bell-State Preparation under Decoherence and Exchange-Coupling Uncertainty}
		
		\author[IITB]{Thanana Nuchkrua}
		\ead{20005387@iitb.ac.in, thanana.nuch@yahoo.com}
		\author[kmutt]{Sudchai Boonto}
		\ead{sudchai.boo@kmutt.ac.th}
		\author[uic]{Xiaoqi Liu}
		\ead{xliu276@uic.edu}
		\author[ntnu]{Woraphrut Kornmaneesang}
		\ead{woraphrut.korn@ntnu.edu.tw}
		
		\affiliation[IITB]{organization={Department of Mechanical Engineering, Indian Institute of Technology Bombay}, city={Mumbai}, country={India}}
		\affiliation[kmutt]{organization={Department of Control Systems and Instrumentation Engineering, King Mongkut's University of Technology Thonburi}, city={Bangkok}, country={Thailand}}
		\affiliation[uic]{organization={Department of Computer Science, University of Illinois Chicago}, city={Chicago}, country={USA}}
		\affiliation[ntnu]{organization={Department of Mechatronic Engineering, National Taiwan Normal University}, city={Taipei}, country={Taiwan}}
		
		\begin{abstract}
			\h{Preparing a two-qubit Bell state by a fixed deadline is hard when decoherence acts and the exchange coupling is known only through finite-shot data. We develop Bayesian model predictive control (BMPC) that learns the coupling while it prepares the state. Multinomial shot batches update a coupling posterior\sh{. Exact Lindblad propagation over each control interval then predicts} how one bounded control sequence performs across the plausible couplings. A trace-distance sensitivity bound limits \sh{the regularized cost that a globally optimal Bayesian plan can lose. The comparison is with} a globally optimal known-coupling plan at the same decision instant and state. Under local regularity assumptions, a second bound limits how far the sequence departs from a local known-coupling solution\sh{. This bound includes} scenario compression and solver stationarity error. In simulations at a low and a high coupling mismatch, BMPC improves the mean terminal fidelity over nominal MPC at both. Comparisons with fixed-prior ensemble and certainty-equivalent MPC show that the gains come mainly from updating the posterior, not from averaging over scenarios. Robust non-learning designs gain more at the high mismatch but lose at the low one\sh{. Only} the controllers that update their posterior beat nominal MPC at both.}
		\end{abstract}
		
		
	\end{frontmatter}
	\section{Introduction}
	\label{sec:introduction}
	\enlargethispage{2\baselineskip}
	
	\begin{revision}
		\tb{Preparing entangled Bell states with high fidelity is a basic task in quantum information processing,} \h{yet} \tb{near-term devices are limited by noise and imperfect control~\citep{Preskill2018nisq}.} \h{Control pulses are designed from a model, so calibration errors and decoherence both degrade them.} \h{Three lines of work tackle this problem.} \tb{First, \emph{robust pulse design} optimizes against model error\sh{.} \citet{Khaneja2005GRAPE} introduced \nt{gradient ascent pulse engineering (GRAPE)} for coupled spin dynamics, \citet{Chen2014SLC} designed controls on sampled members of an inhomogeneous ensemble, and \citet{Baker2025OpenGate} treated robust gate preparation in open environments. Second, \emph{learning-based design} uses trials or data\sh{.} \citet{Yang2020BellClosedLoop} assessed closed-loop learning algorithms, \citet{Li2025RLfD} used reinforcement learning from demonstration, and \citet{Blatz2024BayesPrep} used Bayesian optimization for robust many-body state preparation. Third, \emph{model predictive control} (MPC) re-plans from the current state\sh{.} \citet{goldschmidt2022robust} applied it to robust state preparation, and \citet{Lee2024OpenMPC} to two-level open systems with bounded uncertainty. For identification, Bayesian methods learn Hamiltonian parameters from repeated measurements~\citep{granade2012robust,wiebe2014hamiltonian,Berritta2025Tracking}\sh{.} \citet{Mesbah2018Dual} surveyed stochastic MPC with active uncertainty learning.}
		
		\h{Most of these methods fix a model or robustify against a fixed uncertainty set. Hamiltonian learning, in turn, measures estimation error but not what that error costs the controller. We therefore ask: how does \sh{coupling uncertainty change the cost and pulse sequence of fixed-deadline Bell-state preparation, relative to} a controller that knows the coupling?}
		
		\h{Our Bayesian MPC (BMPC) optimizes one bounded sequence across the plausible couplings, weighted by a posterior that multinomial shot batches update online.} The deadline matters because local amplitude damping does not preserve the pure Bell target. \h{The key observation is that exact Lindblad propagation makes the cost Lipschitz in the coupling, with a gain proportional to the remaining time. Posterior error therefore enters directly into a bound on finite-horizon suboptimality.}
		
		\ts{\textit{Contributions}:} \h{This article extends our preliminary study~\citep{Nuchkrua2026IFAC} from single-qubit regulation to fixed-deadline two-qubit Bell-state preparation.}
		\begin{enumerate}[label=\arabic*),leftmargin=*,itemsep=1pt,topsep=2pt]
			\item \ts{A BMPC formulation for Bell-state preparation under Lindblad decoherence, with exact propagation over each control interval and conditional-mean scenario compression.}
			\item \ts{A finite-time sensitivity bound for parameter-affine Hamiltonian uncertainty. It yields a same-state suboptimality bound relative to the known-coupling optimum \sh{and} a bound on the scenario-compression loss\sh{. Under local regularity, it also yields} sequence-deviation bounds that include solver stationarity error. None assumes posterior contraction.}
			\item \ts{A simulation benchmark against nominal, oracle, fixed-prior ensemble, certainty-equivalent and three non-learning robust designs at two coupling mismatches. Each controller receives the exact simulated plant state, so the benchmark isolates coupling uncertainty from output feedback.}
		\end{enumerate}
		\h{Section~\ref{sec:methods} formulates the problem, designs BMPC and derives the finite-time bounds. Section~\ref{sec:experiments} reports the results, Section~\ref{sec:discussion} discusses them, and Section~\ref{sec:conclusions} concludes.}
	\end{revision}
	
	\textit{Notation.} For operators, $\dagger$ denotes the Hermitian adjoint, $\Tr$ the trace, $\|\cdot\|_1$ the trace norm, and $\|\cdot\|_\infty$ the operator norm. The brackets $[\cdot,\cdot]$ and $\{\cdot,\cdot\}$ are the commutator and anticommutator\cm{, respectively}, $\preceq$ is the positive-semidefinite (Loewner) order, and $\mathbb I$ is the identity. For vectors, $\|\cdot\|_2$ and $\langle\cdot,\cdot\rangle$ are the Euclidean norm and inner product\cm{, respectively}. Bold symbols denote \fb{vectors, in particular} input sequences, and $\nabla$ is the gradient with respect to the sequence. Calligraphic $\mathcal J$ denotes costs and italic $J$ the coupling. A hat marks \cm{a controller-side quantity, such as $\hat\rho_k$ and $\hat J$\sh{. The} subscript $j|k$ marks a quantity predicted at $t_k$ for step $j$, such as $u_{j|k}$\sh{. A} tilde marks a computed solution, such as $\widetilde{\mathbf u}_k^{\mathrm{B},S}$. The superscript $\star$ \sh{on $\theta$ or $J$ marks the true parameter}, as in $\theta^\star$ and $J^\star$\sh{. On a control sequence, it marks a global minimizer}, as in $\mathbf u_k^{\star,\mathrm B}$\sh{. The} subscript $\star$ marks the target state $\rho_\star$.} 

\section{\texorpdfstring{\cl{Preliminaries and problem formulation}}{Preliminaries and problem formulation}}
\label{sec:methods}


Consider a finite-dimensional open quantum system with density operator $\rho(t)$, uncertain parameter $\theta$ in a compact set $\Theta\subset\mathbb R$, and input \clr{value} $u=(u_1,\ldots,u_m)\clr{\in\mathbb R^m}$. In units with $\hbar=1$, the Hamiltonian is \cl{$H(u,\theta)=H_0(\theta)+\sum_{\clr{\alpha}=1}^{m}u_{\clr{\alpha}} H_{\clr{\alpha}}$}\sh{. The} state obeys the Gorini--Kossakowski--Sudarshan--Lindblad (GKSL) equation
\begin{equation}
\dot\rho=\mathcal L_{u,\theta}(\rho)
=-\clr{\mathrm i}[H(u,\theta),\rho]
+\sum_c\!\left(C_c\rho C_c^\dagger-\frac12\{C_c^\dagger C_c,\rho\}\right).
\label{eq:lindblad}
\end{equation}
\cl{Here $\mathcal L_{u,\theta}$ is the Lindblad generator (Liouvillian) for a fixed input value $u$\sh{.} \clr{\sh{A}long a trajectory, \eqref{eq:lindblad} holds with $u=u(t)$, the applied input signal\sh{.}} \sh{The drift Hamiltonian is $H_0(\theta)$}, and $H_{\clr{\alpha}}$ are the control Hamiltonians.} The collapse operators $C_c$ include their rates.  Controls are piecewise constant\sh{:} \clr{$u(t)=u_k$} on $[t_k,t_{k+1})$\sh{, where} \nt{$k$ indexes time steps \sh{and} $\alpha$ input channels}\sh{. The sampling period is $\Delta t$, so} $t_k=k\Delta t$\sh{, and the} terminal time $T_f=K\Delta t$ \sh{is fixed} \cl{after $K$ steps}.  With $\rho_k=\rho(t_k)$, the completely positive, trace-preserving (CPTP) update is \cl{$\rho_{k+1}=\Phi_{\Delta t}(\rho_k,u_k;\theta)$, where $\Phi_{\Delta t}(\cdot,u_k;\theta)=e^{\Delta t\mathcal L_{u_k,\theta}}$}. \begin{lemma}[Physical-state invariance]
\label{lem:physical}
For every piecewise-constant admissible control, the maps $e^{t\mathcal L_{u_k,\theta}}$, $t\ge0$, generated by~\eqref{eq:lindblad}, and in particular $\Phi_{\Delta t}(\cdot,u_k;\theta)$, are completely positive and trace preserving.  Hence a \cl{valid initial state remains} positive semidefinite with unit trace at every sampling instant.
\end{lemma}
\begin{proof}
For fixed $(u_k,\theta)$, $\mathcal L_{u_k,\theta}$ has GKSL form, so $e^{t\mathcal L_{u_k,\theta}}$ is CPTP for every $t\ge0$.  Finite compositions of CPTP maps are CPTP.  Trace preservation also follows directly from $\Tr([H,\rho])=0$ and $\Tr(C_c\rho C_c^\dagger)=\Tr(C_c^\dagger C_c\rho)$.
\end{proof}

For a pure target $\rho_\star=|\psi_\star\rangle\langle\psi_\star|$, state fidelity is \cl{$\mathcal F(\rho,\rho_\star)=\Tr(\rho_\star\rho)$}.

Let $\mathcal U\subset\mathbb R^m$ be the nonempty compact input box.  At $t_k$, let $\hat\rho_k$ denote the state supplied to the controller\sh{.} \clr{\sh{I}n general\sh{, it is} an estimate\sh{. I}n our benchmark\sh{, it is} the exact plant state\sh{.}} \sh{Let} $\mathcal D_k$ \sh{be} the accumulated parameter-identification data, and \cl{$p_k(\theta)\equiv p(\theta\mid\mathcal D_k)$} the posterior used for the decision at $t_k$. The true value $\theta^\star$ is unknown to BMPC.

Define the remaining horizon $N_k=K-k$ and one common decision sequence
$\mathbf u_k=(u_{k|k},\ldots,u_{K-1|k})$ in the feasible box $\mathcal C_k=\mathcal U^{N_k}$. Below, $\mathbf u$ denotes a generic sequence in $\mathcal C_k$. 
The BMPC problem\clr{, with posterior-expected cost $\mathcal J_k^{\mathrm B}$,} is
\begin{equation}
\begin{aligned}
	\mathcal J_k^{\mathrm B}(\mathbf u_k)
	&= \mathbb E_{\theta\sim p_k}[\mathcal J_k(\hat\rho_k,\mathbf u_k;\theta)],\\
	\mathbf u_k^{\star,\mathrm B}
	&\in \arg\min_{\mathbf u_k\in\mathcal C_k} \mathcal J_k^{\mathrm B}(\mathbf u_k),\\
	\rho_{k|k}^\theta
	&= \hat\rho_k,\\
	\rho_{j+1|k}^\theta
	&= \Phi_{\Delta t}(\rho_{j|k}^\theta,u_{j|k};\theta),
	\quad j=k,\ldots,K-1.
\end{aligned}
\label{eq:central_problem}
\end{equation}
\clr{Here $\rho_{j|k}^\theta$ is the} \cm{predicted state under $\theta$}, \clr{and $u_{j|k}$ is the corresponding planned input.} Only the first \nt{input} of the optimized sequence is applied as $u_k$. New data update the posterior before the next solve.  Equation~\eqref{eq:central_problem} is therefore a belief-dependent MPC problem, but not a full dual-control formulation: future measurements are not optimized inside the prediction horizon.

In the numerical study, $\theta=J$ is the exchange-coupling strength\clr{, with true value $J^\star=\theta^\star$}.  \rev{The formulation assumes a separate state input.} \ts{\textit{Problem}: given the posterior $p_k$ and the supplied state $\hat\rho_k$, compute one bounded sequence that minimizes the posterior-expected cost in~\eqref{eq:central_problem}\sh{. Then} quantify how far its cost and sequence are from those of the known-coupling optimum.}

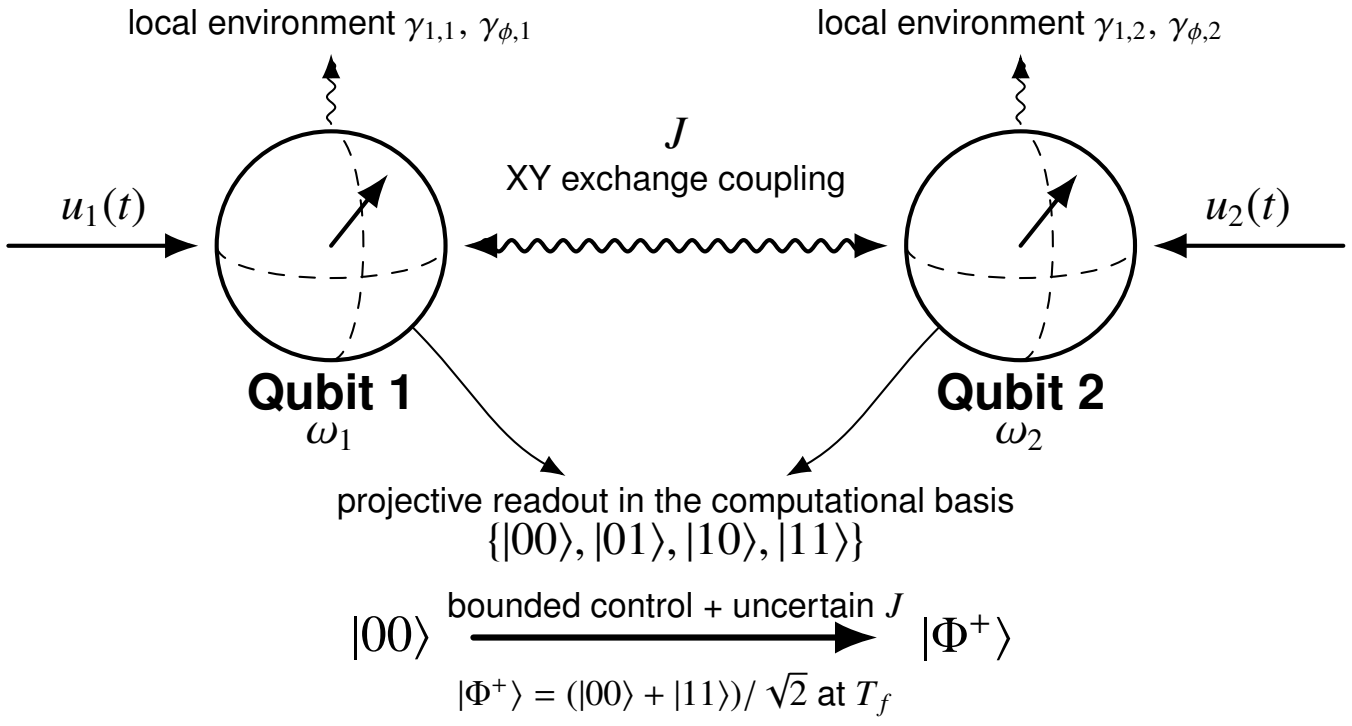
\begin{figure}[t]
\centering
\resizebox{\columnwidth}{!}{%
	\sffamily\begin{tikzpicture}[
		>=Latex,
		line cap=round,
		line join=round,
		every node/.style={font=\small}
		]
		
		\coordinate (Q1) at (-2.35,0.35);
		\coordinate (Q2) at ( 2.35,0.35);
		
		\foreach \Q in {Q1,Q2}{
			\draw[thick] (\Q) circle (0.78);
			\draw[thin,dashed] ($(\Q)+(-0.78,0)$)
			arc[start angle=180,end angle=360,x radius=0.78,y radius=0.22];
			\draw[thin,dashed] ($(\Q)+(0,-0.78)$)
			arc[start angle=-90,end angle=90,x radius=0.22,y radius=0.78];
			\draw[->,thick] (\Q) -- ++(0.39,0.49);
		}
		
		\node[font=\bfseries] at (-2.35,-0.65) {Qubit 1};
		\node at (-2.35,-0.95) {$\omega_1$};
		\node[font=\bfseries] at ( 2.35,-0.65) {Qubit 2};
		\node at ( 2.35,-0.95) {$\omega_2$};
		
		\draw[->,thick] (-4.55,0.35) -- (-3.25,0.35)
		node[midway,above] {$u_1(t)$};
		\draw[->,thick] (4.55,0.35) -- (3.25,0.35)
		node[midway,above] {$u_2(t)$};
		
		\draw[<->,thick,
		decorate,
		decoration={snake,amplitude=1.1pt,segment length=5pt,pre length=1mm,post length=1mm}]
		(-1.45,0.35) -- (1.45,0.35);
		\node[align=center] at (0,0.95)
		{$J$\\[-1mm]\scriptsize XY exchange coupling};  
		
		\draw[->,thin,
		decorate,
		decoration={snake,amplitude=0.8pt,segment length=4pt}]
		(-2.35,1.18) -- (-2.35,1.66);
		\draw[->,thin,
		decorate,
		decoration={snake,amplitude=0.8pt,segment length=4pt}]
		( 2.35,1.18) -- ( 2.35,1.66);
		
		\node[font=\scriptsize] at (-2.35,1.84)
		{local environment $\gamma_{1,1},\,\gamma_{\phi,1}$};
		\node[font=\scriptsize] at ( 2.35,1.84)
		{local environment $\gamma_{1,2},\,\gamma_{\phi,2}$};
		
		\draw[->,thin] ($ (Q1) + (0.55,-0.55) $) to[out=-45,in=150] (-0.75,-1.22);
		\draw[->,thin] ($ (Q2) + (-0.55,-0.55) $) to[out=225,in=30] ( 0.75,-1.22);
		
		\node[align=center] at (0,-1.55)
		{\scriptsize projective readout in the computational basis \\[-1mm]
			$\{|00\rangle,|01\rangle,|10\rangle,|11\rangle\}$};
		
		\node[anchor=east,font=\bfseries] at (-1.55,-2.32)
		{$|00\rangle$};
		\draw[->,very thick] (-1.38,-2.32) -- (1.38,-2.32)
		node[midway,above,font=\scriptsize]
		{bounded control + uncertain $J$};
		\node[anchor=west,font=\bfseries] at (1.55,-2.32)
		{$|\Phi^+\rangle$};
		\node[font=\scriptsize] at (0,-2.70)
		{$|\Phi^+\rangle=(|00\rangle+|11\rangle)/\sqrt{2}$ at $T_f$};
		
	\end{tikzpicture}%
}
\caption{Two-qubit Bell-state preparation model, 
	showing the local control fields, uncertain XY exchange coupling,
	local Lindblad channels, computational-basis readout, and target
	transition $|00\rangle\!\rightarrow\!|\Phi^+\rangle$ at $T_f$.}
\label{fig:problem_motivation}
\end{figure}

Figure~\ref{fig:problem_motivation} shows the two-qubit benchmark, with $\rho_0=|00\rangle\langle00|$ and $\rho_\star=|\Phi^+\rangle\langle\Phi^+|$\clr{, where $|\Phi^+\rangle=(|00\rangle+|11\rangle)/\sqrt2$}.

\subsection{Bayesian MPC design}
\label{sec:method}

Let $y_k$ be the batch at $t_k$ and $\ell_k(\theta)$ its likelihood conditional on $\theta$, the past data, and the applied inputs. Bayes' rule gives
\begin{equation}
p_k(\theta)\propto\ell_k(\theta)\,p_k^-(\theta),
\label{eq:bayes_update}
\end{equation}
where $p_k^-$ is the belief before the batch. Since $\theta$ is fixed, $p_k^-=p_{k-1}$ for $k\ge1$\clr{, and $p_0$ is the prior}\sh{. I}f no batch arrives, $p_k=p_k^-$. Section~\ref{subsec:measurement_model} gives the benchmark likelihood.

For the state-preparation experiments, the cost in~\eqref{eq:central_problem} is   
\begin{equation}
\begin{aligned}
	\mathcal J_k
	&= 1-\mathcal F(\rho_{K|k}^\theta,\rho_\star)
	+\lambda_u\Delta t\cl{\sum_{j=k}^{K-1}\|u_{j|k}\|_2^2}\\
	&\quad+\lambda_{\Delta u}\Bigl[\|u_{k|k}-u_{k-1}\|_2^2\\
	&\qquad\quad+\cl{\sum_{j=k+1}^{K-1}}
	\cl{\|u_{j|k}-u_{j-1|k}\|_2^2}\Bigr]\nt{.}
\end{aligned}
\label{eq:bell_cost}
\end{equation}
Here $\mathcal J_k=\mathcal J_k(\hat\rho_k,\mathbf u_k;\theta)$, \cl{and $\lambda_u,\lambda_{\Delta u}\ge0$ penalize effort and input changes, respectively. The previous input $u_{k-1}$ is initialized to zero in the benchmark.} Its dependence is suppressed in $\mathcal J_k$.

The exact posterior expectation is approximated numerically by deterministic weighted scenarios $\{(\theta_s,w_s)\}_{s=1}^{S}$,
\begin{equation}
\mathcal J_k^{\mathrm{B},S}(\mathbf u)
=\sum_{s=1}^{S}w_s\,\mathcal J_k(\hat\rho_k,\mathbf u;\theta_s).
\label{eq:scenario_objective}
\end{equation}
The weights are nonnegative and sum to one. The dependence of the nodes and weights on $k$ is suppressed.

\begin{figure*}[t]
\centering
\resizebox{0.80\textwidth}{!}{%
	\sffamily\begin{tikzpicture}[
		card/.style={draw=none, fill=none, rounded corners=3pt,
			line width=.5pt, minimum height=17mm, inner sep=0pt},
		lead/.style={card, fill=none, draw=none},
		title/.style={font=\footnotesize\bfseries, text={rgb,255:red,0;green,60;blue,120}, inner sep=0pt},
		detail/.style={font=\scriptsize, inner sep=1pt},
		flow/.style={-{Latex[length=1.6mm,width=1.1mm]}, black!78, line width=.5pt},
		state/.style={flow, black!62, densely dashed, rounded corners=4pt},
		icon/.style={draw=black!75, line width=.5pt, line cap=round, line join=round}
		]
		\node[card,minimum width=31mm] (belief) at (0,0) {};
		\node[card,minimum width=31mm] (scenarios) at (3.7,0) {};
		\node[lead,minimum width=37mm] (optimizer) at (7.72,0) {};
		\node[card,minimum width=31mm] (action) at (11.75,0) {};
		
		\node[title] at ($(belief.center)+(0,.62)$) {Coupling posterior};
		\begin{scope}[shift={(belief.center)}]
			\path[fill=black!13] (-.94,-.34) .. controls (-.36,-.32) and (-.35,.34) ..
			(0,.34) .. controls (.35,.34) and (.36,-.32) .. (.94,-.34) -- cycle;
			\draw[icon] (-1.03,-.34) -- (1.03,-.34);
			\draw[icon] (-.94,-.34) .. controls (-.36,-.32) and (-.35,.34) ..
			(0,.34) .. controls (.35,.34) and (.36,-.32) .. (.94,-.34);
			\draw[black!55,densely dashed] (0,-.34) -- (0,.34);
			\node[detail] at (0,-.62) {$p_k(J)$};
		\end{scope}
		
		\node[title] at ($(scenarios.center)+(0,.62)$) {Weighted scenarios};
		\begin{scope}[shift={(scenarios.center)}]
			\draw[icon] (-1.03,-.04) -- (1.03,-.04);
			\foreach \x/\s in {-.70/1,0/2,.70/3}{
				\fill[black!72] (\x,-.04) circle[radius=1.8pt];
				\node[detail] at (\x,.22) {$J_{\s}$};
			}
			\node[detail] at (0,-.62) {$\{(J_s,w_s)\}_{s=1}^{S}$};
		\end{scope}
		
		\node[title] at ($(optimizer.center)+(0,.62)$) {BMPC optimizer};
		\node[font=\small] at ($(optimizer.center)+(0,.10)$)
		{$\displaystyle\min_{\mathbf u\in\mathcal C_k}
			\mathcal J_k^{\mathrm{B},S}(\mathbf u)$};
		\node[detail] at ($(optimizer.center)+(0,-.33)$)
		{Common sequence $\widetilde{\mathbf u}_k^{\mathrm{B},S}$};
		\node[detail] at ($(optimizer.center)+(0,-.63)$)
		{Horizon $N_k=K-k$};
		
		\node[title] at ($(action.center)+(0,.62)$) {First input};
		\begin{scope}[shift={(action.center)}]
			\draw[icon,black!25] (-1.03,-.28) -- (1.03,-.28);
			\draw[icon,line width=.95pt]
			(-.98,-.04) -- (-.57,-.04) -- (-.57,.29) --
			(-.10,.29) -- (-.10,-.19) -- (.36,-.19) --
			(.36,.09) -- (.97,.09);
			\node[detail] at (0,-.62) {$u_k$};
		\end{scope}
		
		\node[card,minimum width=31mm] (update) at (0,-2.20) {};
		\node[card,minimum width=34mm] (shots) at (5.88,-2.20) {};
		\node[card,minimum width=31mm] (plant) at (11.75,-2.20) {};
		
		\node[title] at ($(update.center)+(0,.62)$) {Bayes update};
		\node[font=\small] at ($(update.center)+(0,.00)$)
		{$p_{k+1}\propto\ell_{k+1}\,p_{k+1}^{-}$};
		\node[detail] at ($(update.center)+(0,-.62)$) {Multinomial likelihood};
		
		\node[title] at ($(shots.center)+(0,.62)$) {Projective readout};
		\begin{scope}[shift={(shots.center)}]
			\draw[icon] (-1.02,-.18) -- (1.02,-.18);
			\foreach \x/\y/\bit in {-.72/.14/00,-.24/.34/01,.24/.02/10,.72/.23/11}{
				\draw[icon,fill=black!18] (\x-.12,-.18) rectangle (\x+.12,\y);
				\node[detail] at (\x,-.36) {$\bit$};
			}
			\node[detail] at (0,-.64) {$\mathbf n_{k+1}$};
		\end{scope}
		
		\node[title] at ($(plant.center)+(0,.62)$) {Lindblad plant};
		\begin{scope}[shift={(plant.center)}]
			\foreach \x/\q/\lx in {-.66/1/-1.13,.66/2/1.13}{
				\begin{scope}[shift={(\x,.04)}]
					\draw[black!78,line width=.6pt] (0,0) circle[radius=.34];
					\draw[black!78,line width=.35pt,dashed] (-.34,0)
					arc[start angle=180,end angle=360,x radius=.34,y radius=.096];
					\draw[black!78,line width=.35pt,dashed] (0,-.34)
					arc[start angle=-90,end angle=90,x radius=.096,y radius=.34];
					\draw[black!78,line width=.6pt,-{Latex[length=1.1mm,width=.95mm]}] (0,0) -- (.17,.214);
				\end{scope}
				\node[detail] at (\lx,-.20) {\q};
			}
			\draw[black!72,line width=.6pt,
			{Latex[length=1mm,width=.9mm]}-{Latex[length=1mm,width=.9mm]},
			decorate,decoration={snake,amplitude=.65pt,segment length=2.7pt,
				pre length=1.2mm,post length=1.2mm}]
			(-.31,.04) -- (.31,.04);
			\node[detail] at (0,-.62) {True coupling $J^\star$};
		\end{scope}
		
		\draw[flow] (belief.east) -- (scenarios.west);
		\draw[flow] (scenarios.east) -- (optimizer.west);
		\draw[flow] (optimizer.east) -- (action.west);
		\draw[flow] (action.south) -- (plant.north);
		\draw[flow] (plant.west) -- node[detail,above=1pt] {If scheduled} (shots.east);
		\draw[flow] (shots.west) -- (update.east);
		\draw[flow] (update.north) -- node[detail,right=3pt] {Next solve} (belief.south);
		
		\draw[state] ([xshift=-9mm]plant.north) -- (10.85,-1.10)
		-- node[detail,above=1pt] {State input $\hat\rho_{k+1}$}
		(7.72,-1.10) -- (optimizer.south);
	\end{tikzpicture}%
}
\caption{Closed-loop Bayesian MPC for uncertain two-qubit coupling (Algorithm~\ref{alg:bmpc}). Scheduled computational-basis shots update the posterior; the supplied state (dashed) enters the next solve.}
\label{fig:bmpc_architecture}
\end{figure*}
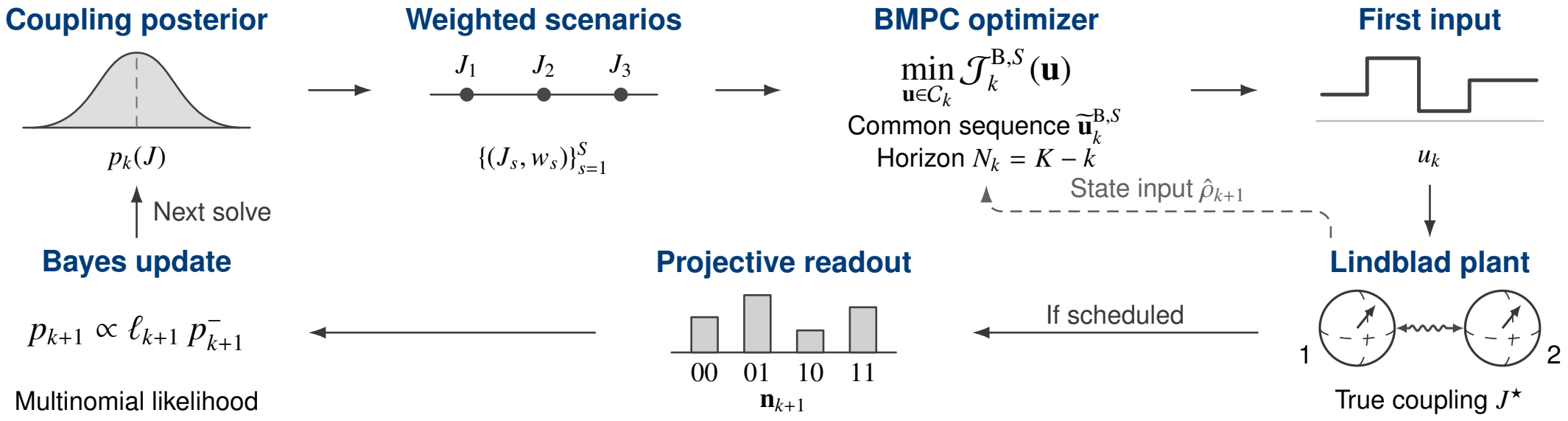

Figure~\ref{fig:bmpc_architecture} summarizes the information and control flow.  Measurement batches are interpreted as repeated identically prepared copies (or an equivalent ensemble protocol), not repeated destructive measurements of one undisturbed two-qubit realization. Algorithm~\ref{alg:bmpc} lists one closed-loop run.

\begin{algorithm}[t]
\footnotesize
\SetInd{0.4em}{0.7em}
\caption{Fixed-deadline BMPC with online coupling inference}
\label{alg:bmpc}
\KwInput{$\rho_0$, $p_0(J)$, grid $\mathcal G_J$, $\Delta t$, $K$, $\mathcal U$, measurement times $\mathcal T_{\rm meas}$.}
\KwOutput{Applied controls and posterior sequence.}
Set $\hat\rho_0=\rho_0$ and $\rho_0^{(J)}=\rho_0$ for $J\in\mathcal G_J$\;
\For{$k=0,\ldots,K-1$}{
	Compress $p_k(J)$ into $S$ equal-mass conditional-mean scenarios $\{(J_s,w_s)\}_{s=1}^{S}$\;
	Approximately minimize~\eqref{eq:scenario_objective} over $\mathcal C_k$ to obtain $\widetilde{\mathbf u}_k^{\mathrm{B},S}$\;
	Apply its first input as $u_k$ to the plant\;
	Obtain $\hat\rho_{k+1}$ and propagate the grid states $\rho_{k+1}^{(J)}$ using $u_k$\;
	Carry forward $p_{k+1}\leftarrow p_k$\;
	\If{$t_{k+1}\in\mathcal T_{\rm meas}$}{
		Acquire the batch $\mathbf n_{k+1}$ and update $p_{k+1}$ by~\eqref{eq:bayes_update} using the grid states\;
	}
	Shift the sequence to initialize the next solve, if $k+1<K$\;
}
\end{algorithm}

\subsection{Finite-time posterior-to-oracle analysis}
\label{sec:theory}

For the present two-qubit model, write \cl{$H(u,J)=H_{\clr{\rm loc}}(u)+JH_J$ with $H_J=\tfrac12(X_1X_2+Y_1Y_2)$} \sh{, where} \clr{$X_i,Y_i$ \sh{are} Pauli operators on qubit $i$}\sh{. The term} $H_{\clr{\rm loc}}(u)$ collects the $J$-independent \clr{local} drift and drive terms, given explicitly in~\eqref{eq:twoqubit_hamiltonian}. The collapse operators are fixed. The trace distance is \cl{$D(\rho,\rho')=\tfrac12\|\rho-\rho'\|_1$}, and $\tau_k=N_k\Delta t=T_f-t_k$ \sh{is} the remaining physical time.

\begin{revision}
Throughout this section, comparisons are conditional on the same
\cm{$\mathcal D_k$, $\hat\rho_k$ and $u_{k-1}$}.
Write \cl{the exchange-coupling sensitivity gain} $a_k=\tau_k\|H_J\|_\infty$. Let $\mathbb P_k$ and $\mathbb E_k$ denote
posterior probability and expectation given $\mathcal D_k$\cm{, respectively,} \clr{(so $\mathbb E_k=\mathbb E_{J\sim p_k}$)}. Assume $J$ has
a finite posterior second moment. In this section, write
$\mathcal J_k(\mathbf u;J)$ for $\mathcal J_k(\hat\rho_k,\mathbf u;J)$.

\begin{deeprevision}
	\begin{lemma}[Exact finite-time sensitivity for parameter-affine Hamiltonian uncertainty]
		\label{lem:exact_param_sensitivity}
		{Consider $H(u,\theta)=\clr{H(u,0)}+\theta H_\theta$, where $H_\theta$ is a fixed Hermitian parameter-direction operator, with collapse operators independent of $\theta$. For any admissible common control sequence and any $\theta,\theta'\in\Theta$, exact Lindblad propagation from the same density operator satisfies}
		\begin{equation}
			{D(\rho_{K|k}^{\theta},\rho_{K|k}^{\theta'})
				\le \tau_k\|H_\theta\|_\infty|\theta-\theta'|.}
			\label{eq:terminal_trace_bound}
		\end{equation}
		{The estimate is uniform over $\mathcal C_k$. For the present exchange-coupling model, $\theta=J$, \clr{$H(u,0)=H_{\rm loc}(u)$,} $H_\theta=H_J$, $\|H_J\|_\infty=1$ \clr{(its eigenvalues are $1,-1,0,0$)}, and hence the right-hand side is $a_k|J-J'|$.}
	\end{lemma}
	\begin{proof}
		Any positive trace-preserving linear map, such as the CPTP maps of Lemma~\ref{lem:physical}, contracts the trace norm on Hermitian operators. On a fixed control interval let $A=\mathcal L_{u,\theta}$ and $B=\mathcal L_{u,\theta'}$. Duhamel's identity gives
		\[
		e^{\Delta t A}-e^{\Delta t B}
		=\int_0^{\Delta t}e^{(\Delta t-v)A}(A-B)e^{vB}\,\mathrm dv .
		\]
		{Because the dissipative part is independent of $\theta$, $(A-B)(W)=-\mathrm i(\theta-\theta')[H_\theta,W]$ \clr{for every operator $W$}.} For $\rho_v=e^{vB}(\rho)$, \clr{which is a density operator,} $\|[H_\theta,\rho_v]\|_1\le2\|H_\theta\|_\infty$, and therefore
		\[
		D(\Phi_{\Delta t}(\rho,u;\theta),\Phi_{\Delta t}(\rho,u;\theta'))
		\le\Delta t\|H_\theta\|_\infty|\theta-\theta'|.
		\]
		Insert and subtract $\Phi_{\Delta t}(\rho_{j|k}^{\theta'},u_{j|k};\theta)$ in the next-step difference. With
		$\delta_j=D(\rho_{j|k}^{\theta},\rho_{j|k}^{\theta'})$, contractivity gives
		$\delta_{j+1}\le\delta_j+\Delta t\|H_\theta\|_\infty|\theta-\theta'|$.
		Summing from $\delta_k=0$ proves~\eqref{eq:terminal_trace_bound}; no estimate depends on the selected common controls.
	\end{proof}
\end{deeprevision}

Define \cl{the \clr{known-coupling (oracle)} objective and the posterior mean-square coupling error} \cl{$\mathcal J_k^{\mathrm O}(\mathbf u)=\mathcal J_k(\mathbf u;J^\star)$ and $\varepsilon_k=\mathbb E_k[(J-J^\star)^2]$}\cm{, respectively}. The error decomposes as
$\varepsilon_k=\operatorname{Var}_k(J)+(\mathbb E_k[J]-J^\star)^2$;
posterior narrowing alone does not establish contraction about the truth.
Because $\varepsilon_k$ involves the unknown $J^\star$, the bounds below
are not computable online.

\begin{corollary}[Uniform posterior-to-oracle objective bound]
	\label{cor:objective_bound}
	For \eqref{eq:bell_cost},
	\begin{equation*}
		\sup_{\mathbf u\in\mathcal C_k}
		|\mathcal J_k^{\mathrm B}(\mathbf u)-\mathcal J_k^{\mathrm O}(\mathbf u)|
		\le a_k\sqrt{\varepsilon_k}.
	\end{equation*}
\end{corollary}
\begin{proof}
	For a traceless Hermitian $\cl{W}=\cl{W}_+-\cl{W}_-$,
	$\Tr \cl{W}_+=\Tr \cl{W}_-=\|\cl{W}\|_1/2$; hence for $0\preceq P\preceq \cl{\mathbb I}$,
	$|\Tr(P\cl{W})|\le\|\cl{W}\|_1/2$.
	Apply this to $P=\rho_\star$ and $\cl{W}=\rho_{K|k}^{J}-\rho_{K|k}^{J'}$.
	The effort and slew penalties are independent of $J$ for the same
	$\mathbf u$ and $u_{k-1}$. Thus\clr{, by Lemma~\ref{lem:exact_param_sensitivity},}
	\[
	|\mathcal J_k(\mathbf u;J)-\mathcal J_k(\mathbf u;J')|\le a_k|J-J'|.
	\]
	For every feasible $\mathbf u$ it follows that
	\begin{align*}
		|\mathcal J_k^{\mathrm B}(\mathbf u)-\mathcal J_k^{\mathrm O}(\mathbf u)|
		&\le\mathbb E_k|\mathcal J_k(\mathbf u;J)-\mathcal J_k(\mathbf u;J^\star)|\\
		&\le a_k\mathbb E_k|J-J^\star|
		\le a_k\sqrt{\mathbb E_k[(J-J^\star)^2]}.
	\end{align*}
	The right-hand side is independent of $\mathbf u$.
\end{proof}

\begin{thm}[\deeprev{Known-coupling suboptimality bound for globally optimal plans}]
	\label{thm:oracle_regret}
	Let $\mathbf u_k^{\star,\mathrm B}$ and $\mathbf u_k^{\star,\mathrm O}$
	be global minimizers of \cm{$\mathcal J_k^{\mathrm B}$ and $\mathcal J_k^{\mathrm O}$, respectively,} over
	$\mathcal C_k$. Then
	\begin{equation*}
		0\le \mathcal J_k^{\mathrm O}(\mathbf u_k^{\star,\mathrm B})
		-\mathcal J_k^{\mathrm O}(\mathbf u_k^{\star,\mathrm O})
		\le2a_k\sqrt{\varepsilon_k}.
	\end{equation*}
	\deeprev{This is a same-state, single-decision suboptimality bound} \clr{on the regularized remaining-horizon objective\sh{. It is} not cumulative regret over the implemented trajectory or a comparison of terminal fidelities alone.} No convexity or uniqueness is required.
\end{thm}
\begin{proof}
	\cl{Continuity on the compact box ensures that global minimizers exist. Posterior integration preserves this continuity, because the fidelity is bounded and the penalties are continuous on the compact control set.} Put $\Delta_k=a_k\sqrt{\varepsilon_k}$ and abbreviate the
	minimizers by $\mathbf b^{\clr{\star}}$ \cm{and} $\mathbf o^{\clr{\star}}$\cm{, respectively}. The exact identity
	\begin{align*}
		\mathcal J_k^{\mathrm O}(\mathbf b^{\clr{\star}})-\mathcal J_k^{\mathrm O}(\mathbf o^{\clr{\star}})
		&=[\mathcal J_k^{\mathrm O}-\mathcal J_k^{\mathrm B}](\mathbf b^{\clr{\star}})\\
		&\quad+[\mathcal J_k^{\mathrm B}(\mathbf b^{\clr{\star}})-\mathcal J_k^{\mathrm B}(\mathbf o^{\clr{\star}})]\\
		&\quad+[\mathcal J_k^{\mathrm B}-\mathcal J_k^{\mathrm O}](\mathbf o^{\clr{\star}})
	\end{align*}
	has first and third terms at most $\Delta_k$ in magnitude and a
	nonpositive middle term. Oracle global optimality supplies the lower
	bound. \cl{Thus the known-coupling suboptimality tends to zero whenever $a_k\sqrt{\varepsilon_k}$ does. At a fixed remaining horizon, this holds if $\varepsilon_k\to0$, i.e.\ if the posterior concentrates at $J^\star$.}
	Such concentration is not proved by this theorem.
\end{proof}

The next results concern specified local solutions or iterates. Below, $\mathbf b$ and $\mathbf o$ \clr{denote} local minimizers \cm{of $\mathcal J_k^{\mathrm B}$ and $\mathcal J_k^{\mathrm O}$, respectively,} and $\cl{\mathbf x}$ a computed iterate.
\begin{assumption}[Local optimizer regularity]
	\label{ass:bmpc}
	Let $\mathcal V_k$ be an open convex neighborhood containing all local solutions or iterates compared. Let $I_k$ be a compact interval
	containing $J^\star$ and the posterior support (hence all conditional-mean scenario nodes).
	\begin{enumerate}[label=(A\arabic*),leftmargin=*]
		\item $\mathcal J_k^{\mathrm O}$ is continuously differentiable and
		$\cl{\mu_k}$-strongly convex on $\mathcal V_k$, with \cl{curvature modulus} $\cl{\mu_k}>0$.
		For all $\cl{\mathbf v},\cl{\mathbf w}\in\mathcal V_k$,
		\[
		\mathcal J_k^{\mathrm O}(\cl{\mathbf w})\ge \mathcal J_k^{\mathrm O}(\cl{\mathbf v})
		+\langle\nabla \mathcal J_k^{\mathrm O}(\cl{\mathbf v}),\cl{\mathbf w}-\cl{\mathbf v}\rangle
		+\tfrac{\cl{\mu_k}}{2}\|\cl{\mathbf w}-\cl{\mathbf v}\|_2^2.
		\]
		\item There is a \cl{gradient-sensitivity constant} $L_{g,k}\ge0$ such that for $\mathbf u\in\mathcal V_k\cap\mathcal C_k$ and $J,J'\in I_k$,
		\begin{equation*}
			\|\nt{\nabla}\mathcal J_k(\mathbf u;J)
			-\nt{\nabla}\mathcal J_k(\mathbf u;J')\|_2
			\le L_{g,k}|J-J'|.
		\end{equation*}
		\item The objective gradients are posterior-integrable and
		$\nabla \mathcal J_k^{\mathrm B}=\mathbb E_k[\nt{\nabla}\mathcal J_k(\cdot;J)]$.
	\end{enumerate}
\end{assumption}
The exact finite-dimensional matrix exponential is smooth. A uniform
bound on $\partial_J\nt{\nabla}\mathcal J_k$ on the control box and $I_k$
therefore supplies (A2) by integration along $[J,J']$\sh{. C}ompactness
also justifies (A3). The optimizer bounds use the case $J'=J^\star$. Local positive curvature
and membership of the compared points in one such neighborhood remain
substantive assumptions, not consequences of smooth propagation.

\begin{thm}[\clr{Local BMPC optimizer deviation bound}]
	\label{thm:bmpc_oracle}
	Let $\mathbf o_k$ and $\mathbf b_k$
	be constrained local minimizers of $\mathcal J_k^{\mathrm O}$ and $\mathcal J_k^{\mathrm B}$, respectively, over $\mathcal C_k$ and in
	$\mathcal V_k$. Under Assumption~\ref{ass:bmpc},
	\begin{equation*}
		\|\mathbf b_k-\mathbf o_k\|_2
		\le\frac{L_{g,k}}{\cl{\mu_k}}\sqrt{\varepsilon_k}.
	\end{equation*}
	This compares the specified local solutions\sh{. It} does not establish
	existence or tracking of a local branch, or convergence to a global
	optimizer. For a family of comparisons, convergence follows if
	$(L_{g,k}/\cl{\mu_k})\sqrt{\varepsilon_k}\to0$, with all compared points
	remaining in their stated neighborhoods.
\end{thm}
\begin{proof}
	Write $\mathbf o=\mathbf o_k$, $\mathbf b=\mathbf b_k$, and
	$\mathbf d=\mathbf b-\mathbf o$. Adding (A1) with $(\cl{\mathbf v},\cl{\mathbf w})=(\mathbf o,\mathbf b)$
	and $(\mathbf b,\mathbf o)$ gives
	\[
	\cl{\mu_k}\|\mathbf d\|_2^2\le
	\langle\nabla \mathcal J_k^{\mathrm O}(\mathbf b)
	-\nabla \mathcal J_k^{\mathrm O}(\mathbf o),\mathbf d\rangle.
	\]
	Convexity of $\mathcal C_k$ and $\mathcal V_k$ makes the joining segment
	feasible and contained in the neighborhood. One-sided derivatives at
	the local minimizers imply
	\[
	\langle\nabla \mathcal J_k^{\mathrm O}(\mathbf o),\mathbf d\rangle\ge0,
	\qquad\langle\nabla \mathcal J_k^{\mathrm B}(\mathbf b),\mathbf d\rangle\le0.
	\]
	Using (A2)--(A3) and Cauchy--Schwarz,
	\begin{align*}
		\|\nabla \mathcal J_k^{\mathrm B}(\mathbf u)-\nabla \mathcal J_k^{\mathrm O}(\mathbf u)\|_2
		&\le\mathbb E_k\|\nabla \mathcal J_k(\mathbf u;J)-\nabla \mathcal J_k(\mathbf u;J^\star)\|_2\\
		&\le L_{g,k}\mathbb E_k|J-J^\star|
		\le L_{g,k}\sqrt{\varepsilon_k}.
	\end{align*}
	Insert and subtract $\nabla \mathcal J_k^{\mathrm B}(\mathbf b)$ in the
	strong-monotonicity inequality. The two first-order inequalities yield
	\[
	\cl{\mu_k}\|\mathbf d\|_2^2\le
	\langle\nabla \mathcal J_k^{\mathrm O}(\mathbf b)
	-\nabla \mathcal J_k^{\mathrm B}(\mathbf b),\mathbf d\rangle
	\le L_{g,k}\sqrt{\varepsilon_k}\|\mathbf d\|_2.
	\]
	Divide by $\cl{\mu_k}\|\mathbf d\|_2$ when $\mathbf d\ne0$; otherwise the conclusion holds
	without division.
\end{proof}

\begin{corollary}[Conditional-mean posterior scenarios]
	\label{cor:scenario_compression}
	At fixed $k$, let $\{\mathcal A_s\}_{s=1}^S$ be a measurable partition of a probability
	space carrying the posterior $J$. Set $w_s=\mathbb P_k(\mathcal A_s)>0$,
	$J_s=\mathbb E_k[J\mid\mathcal A_s]$, and define the scenario random variable $Q_S$ by $Q_S=J_s$ on $\mathcal A_s$.
	The space may include an auxiliary coordinate to split grid-point mass
	across cells. Define \cl{the compression error $q_{k,S}$ by}
	\[
	q_{k,S}^2=\mathbb E_k[(J-Q_S)^2].
	\]
	Then
	\begin{equation*}
		\sup_{\mathbf u\in\mathcal C_k}|\mathcal J_k^{\mathrm{B},S}(\mathbf u)-\mathcal J_k^{\mathrm B}(\mathbf u)|
		\le a_kq_{k,S}.
	\end{equation*}
	\deeprev{Moreover, if $\mathbf u_k^{\star,\mathrm B}$ globally minimizes $\mathcal J_k^{\mathrm B}$ and $\mathbf u_k^{\star,\mathrm{B},S}$ globally minimizes $\mathcal J_k^{\mathrm{B},S}$ over $\mathcal C_k$, then}
	\begin{equation}
		\deeprev{0\le
			\mathcal J_k^{\mathrm B}(\mathbf u_k^{\star,\mathrm{B},S})
			-\mathcal J_k^{\mathrm B}(\mathbf u_k^{\star,\mathrm B})
			\le 2a_kq_{k,S}.}
		\label{eq:scenario_compression_gap}
	\end{equation}
	Define \cl{the scenario-to-truth error} $r_{k,S}=(\varepsilon_k-q_{k,S}^2)^{1/2}$, which is real by the proof below.
	For a global minimizer $\mathbf u_k^{\star,\mathrm{B},S}$ of $\mathcal J_k^{\mathrm{B},S}$, define its single-decision known-coupling suboptimality as
	\[
	G_{k,S}=\mathcal J_k^{\mathrm O}(\mathbf u_k^{\star,\mathrm{B},S})
	-\mathcal J_k^{\mathrm O}(\mathbf u_k^{\star,\mathrm O}).
	\]
	Then
	\begin{equation}
		0\le G_{k,S}\le2a_kr_{k,S}\le2a_k\sqrt{\varepsilon_k}.
		\label{eq:scenario_global_gap}
	\end{equation}
	Under Assumption~\ref{ass:bmpc}, let $\mathbf b_{k,S}$ be a constrained local
	minimizer of $\mathcal J_k^{\mathrm{B},S}$ in $\mathcal V_k$, and let
	$\mathbf o_k$ be a local oracle minimizer as in Theorem~\ref{thm:bmpc_oracle}. Then
	\begin{equation}
		\|\mathbf b_{k,S}-\mathbf o_k\|_2
		\le\frac{L_{g,k}}{\cl{\mu_k}}r_{k,S}
		\le\frac{L_{g,k}}{\cl{\mu_k}}\sqrt{\varepsilon_k}.
		\label{eq:scenario_oracle_gap}
	\end{equation}
\end{corollary}
\begin{proof}
	Write $Q=Q_S$. Since $\mathbb E_k[J-Q\mid\mathcal A_s]=0$,
	\begin{align*}
		\varepsilon_k
		&=\mathbb E_k[(J-Q+Q-J^\star)^2]\\
		&=q_{k,S}^2+\mathbb E_k[(Q-J^\star)^2],
	\end{align*}
	the cross term vanishing by conditioning on the cell. This proves both
	$q_{k,S}^2\le\varepsilon_k$ and
	$r_{k,S}^2=\mathbb E_k[(Q-J^\star)^2]$.
	Since $\mathcal J_k^{\mathrm{B},S}(\mathbf u)=\mathbb E_k[\mathcal J_k(\mathbf u;Q)]$,
	the pairwise objective bound in Corollary~\ref{cor:objective_bound}'s proof gives
	\[
	|\mathcal J_k^{\mathrm{B},S}(\mathbf u)-\mathcal J_k^{\mathrm B}(\mathbf u)|
	\le a_k\mathbb E_k|Q-J|\le a_kq_{k,S}.
	\]
	\deeprev{For \eqref{eq:scenario_compression_gap}, add and subtract $\mathcal J_k^{\mathrm{B},S}$ at the two global minimizers. The middle term is nonpositive by optimality of $\mathbf u_k^{\star,\mathrm{B},S}$, and the two remaining terms are each at most $a_kq_{k,S}$ in magnitude.} Comparing $Q$ directly with $J^\star$ gives
	\begin{align*}
		\sup_{\mathbf u\in\mathcal C_k}|\mathcal J_k^{\mathrm{B},S}(\mathbf u)-\mathcal J_k^{\mathrm O}(\mathbf u)|
		&\le a_k\mathbb E_k|Q-J^\star|\le a_kr_{k,S},\\
		\|\nabla \mathcal J_k^{\mathrm{B},S}(\mathbf u)-\nabla \mathcal J_k^{\mathrm O}(\mathbf u)\|_2
		&\le L_{g,k}\mathbb E_k|Q-J^\star|\le L_{g,k}r_{k,S}.
	\end{align*}
	\cl{The known-coupling suboptimality decomposition then gives $2a_kr_{k,S}$ in \eqref{eq:scenario_global_gap}. Similarly, the local argument of Theorem~\ref{thm:bmpc_oracle} with the direct gradient bound gives \eqref{eq:scenario_oracle_gap}.} The outer inequalities use
	$r_{k,S}\le\sqrt{\varepsilon_k}$.
\end{proof}

\begin{remark}
	\label{rem:ce}
	Since $r_{k,S}^2=(\mathbb E_k[J]-J^\star)^2+\operatorname{Var}_k(Q_S)$, the bounds
	of Corollary~\ref{cor:scenario_compression} are smallest for $S=1$, where
	$r_{k,1}=|\mathbb E_k[J]-J^\star|$. \deeprev{They therefore do not imply that multi-scenario BMPC must outperform certainty-equivalent MPC\sh{. These} bounds measure suboptimality relative to the known-coupling optimum, not the intrinsic value of posterior averaging. By contrast, \eqref{eq:scenario_compression_gap} isolates the optimization loss caused by scenario compression.}
\end{remark}

\begin{proposition}[Implemented local-deviation decomposition]
	\label{prop:solver_residual}
	Assume Assumption~\ref{ass:bmpc} and the conditional-mean scenario
	construction above. Let $\cl{\mathbf x}=\widetilde{\mathbf u}_k^{\mathrm{B},S}
	\in\mathcal C_k\cap\mathcal V_k$ be the computed sequence and
	$\cl{\mathbf o}=\mathbf o_k$ the constrained local oracle minimizer in $\mathcal V_k$. Use the outward normal cone
	\[
	\cl{\mathcal N}_{\mathcal C_k}(\cl{\mathbf x})=\{\nu:\langle \nu,z-\cl{\mathbf x}\rangle\le0
	\text{ for every }z\in\mathcal C_k\}.
	\]
	Define \cl{the stationarity residual} \cl{$\eta_k=\operatorname{dist}_2(0,\nabla \mathcal J_k^{\mathrm{B},S}(\cl{\mathbf x}) +\cl{\mathcal N}_{\mathcal C_k}(\cl{\mathbf x}))$}, where $\operatorname{dist}_2$ is Euclidean distance to a set. Then
	\begin{equation*}
		\|\cl{\mathbf x}-\cl{\mathbf o}\|_2\le
		\frac{L_{g,k}r_{k,S}+\eta_k}{\cl{\mu_k}}.
	\end{equation*}
\end{proposition}
\begin{proof}
	The normal cone is nonempty and closed, so the distance from
	$-\nabla \mathcal J_k^{\mathrm{B},S}(\cl{\mathbf x})$ to this cone is attained in finite
	dimensions. Choose $\nu\in \cl{\mathcal N}_{\mathcal C_k}(\cl{\mathbf x})$ and
	$\cl{\xi}=\nabla \mathcal J_k^{\mathrm{B},S}(\cl{\mathbf x})+\nu$ with $\|\cl{\xi}\|_2=\eta_k$.
	For $\mathbf d=\cl{\mathbf x}-\cl{\mathbf o}$, the normal-cone definition gives $\langle \nu,\mathbf d\rangle\ge0$,
	while local optimality of $\cl{\mathbf o}$ along the feasible segment to $\cl{\mathbf x}$ gives
	$\langle\nabla \mathcal J_k^{\mathrm O}(\cl{\mathbf o}),\mathbf d\rangle\ge0$.
	Strong monotonicity therefore yields
	\begin{align*}
		\cl{\mu_k}\|\mathbf d\|_2^2
		&\le\langle\nabla \mathcal J_k^{\mathrm O}(\cl{\mathbf x})-\nabla \mathcal J_k^{\mathrm O}(\cl{\mathbf o}),\mathbf d\rangle\\
		&=\langle\nabla \mathcal J_k^{\mathrm O}(\cl{\mathbf x})-\nabla \mathcal J_k^{\mathrm{B},S}(\cl{\mathbf x}),\mathbf d\rangle
		+\langle \cl{\xi}-\nu-\nabla \mathcal J_k^{\mathrm O}(\cl{\mathbf o}),\mathbf d\rangle\\
		&\le\big(\|\nabla \mathcal J_k^{\mathrm O}(\cl{\mathbf x})-\nabla \mathcal J_k^{\mathrm{B},S}(\cl{\mathbf x})\|_2
		+\eta_k\big)\|\mathbf d\|_2.
	\end{align*}
	Insert the direct gradient estimate from Corollary~\ref{cor:scenario_compression}
	and divide when $\mathbf d\ne0$.
\end{proof}
\fb{The bound is conditional on the local curvature and neighborhood assumptions. A fixed iteration count or warm start does not certify $\eta_k$.} \auditrev{\sh{Section~\ref{subsec:fixed_state_diagnostic} reports these residuals.}}
\end{revision}

\begin{remark}
\cl{Theorem~\ref{thm:oracle_regret} is a global statement about the ideal exact-posterior optimization problem. It does not assert that a nonconvex numerical solver finds a global minimizer.}  The local bounds apply only under Assumption~\ref{ass:bmpc}.  None of these results claims global closed-loop stability or asymptotic invariance of the Bell target.  \cl{Instead, they provide finite-time error bounds suited to the fixed-deadline preparation task. }\clr{These bounds quantify posterior-induced suboptimality and control-sequence deviation relative to the known-coupling reference,} \auditrev{with an additional term for solver stationarity.}
\end{remark}

\section{\texorpdfstring{\cl{Results}}{Results}}
\label{sec:experiments}

\subsection{Reference two-qubit benchmark}
\label{subsec:two_qubit}
\begin{table}[t]
\centering
\caption{Benchmark, inference and solver settings.}
\label{tab:numerical_settings}
\resizebox{\columnwidth}{!}{%
	\begin{tabular}{llll}
		\toprule
		Setting & Value & Setting & Value \\
		\midrule
		$T_f$, $\Delta t$, $K$ & $8$, $0.20$, $40$ & Grid $\mathcal G_J$ & $0.12{:}0.0005{:}0.28$ \\
		Control bound & $|u_{\clr{\alpha}}|\le2.5$ & $\mathcal T_{\rm meas}$ & $0.4,0.8,\ldots,6.4$ \\
		$\lambda_u$, $\lambda_{\Delta u}$ & $10^{-5}$, $10^{-4}$ & $N_{\rm shot}$ & $200$ \\
		Prior $p_0(J)$ & \clr{Gaussian, mean $0.20$, s.d.\ $0.04$,} on $\mathcal G_J$ & Scenarios & $S=3$ equal-mass cells \\
		Iterations (max.) & $10$ first; $4$ thereafter & Bootstrap & $10{,}000$ resamples \\
		\bottomrule
	\end{tabular}%
}
\end{table}

\rev{Bell-state preparation is a benchmark for bounded and closed-loop control~\citep{Li2023BoundedBell,Yang2020BellClosedLoop}. We use a normalized exchange-coupled model to study coupling uncertainty, finite-shot inference, and decoherence.}

The benchmark Hamiltonian is
\begin{equation}
\begin{aligned}
	H(u(t),J)
	&=-\frac{\omega_1}{2}Z_1-\frac{\omega_2}{2}Z_2
	+\frac{J}{2}(X_1X_2+Y_1Y_2)\\
	&\quad+\frac{u_1(t)}{2}X_1+\frac{u_2(t)}{2}X_2,
\end{aligned}
\label{eq:twoqubit_hamiltonian}
\end{equation}
where \clr{$m=2$,} \cl{$\omega_i$ are the qubit transition frequencies and} $X_i,Y_i,Z_i$ act as Pauli matrices on qubit $i$ and as identity on the other qubit. \sh{Let} $\sigma_-^{(i)}=|0\rangle\langle1|$ \sh{act} on qubit $i$ and \sh{as} identity on the other\sh{. The} collapse operators \cl{with relaxation rates $\gamma_{1,i}$ and dephasing rates $\gamma_{\phi,i}$} are \cl{$C_{1,i}=\sqrt{\gamma_{1,i}}\,\sigma_-^{(i)}$ and $C_{\phi,i}=\sqrt{\gamma_{\phi,i}/2}\,Z_i$}\cm{, respectively}. Here $Z_i|0\rangle=|0\rangle$, \cl{so $|0\rangle$ is the lower eigenstate of $-(\omega_i/2)Z_i$. With this convention, $C_{1,i}$ relaxes each qubit toward its ground state, and} $\rho_0=|00\rangle\langle00|$ is the ground state of the drift. The density matrix is propagated by the exact \fb{Liouvillian exponential on each control interval}.

\nt{\rev{In normalized units with $\omega_1=1$, we set $\omega_2=1.07$, $J_{\rm nom}=0.20$,
	$(\gamma_{1,1},\gamma_{1,2})=(0.010,0.012)$, and
	$(\gamma_{\phi,1},\gamma_{\phi,2})=(0.006,0.007)$.
	The time grid and input bounds in Table~\ref{tab:numerical_settings} apply to all controllers.}}
	
	For the nominal closed system, the drift (including exchange) and the two local $X$ drives generate a Lie algebra of dimension $15=\dim\mathfrak{su}(4)$. A bounded reference pulse gives terminal fidelity $0.96614$ at $T_f=8$ in the closed nominal model. \cl{This establishes controllability of the closed system only. With the decoherence rates \sh{above}, all observed terminal fidelities, including those of the numerical oracle, remain below $0.90$.} \fb{Applied open loop to the Lindblad plant, this pulse gives terminal fidelities $0.878$ and $0.723$ at $J^\star/J_{\rm nom}=0.70$ and $1.30$\cm{, respectively}.} Because $H_J|00\rangle=0$, the readout carries information about $J$ only after \cl{the drives populate $|01\rangle$ and $|10\rangle$. Identifiability therefore depends on the applied controls,} which BMPC does not optimize for information gain. Along the reference pulse, the multinomial Fisher information of the sixteen batches gives Cram\'er--Rao bounds of $3.1\times10^{-3}$, $3.2\times10^{-3}$ and $3.3\times10^{-3}$ at $J=0.14$, $0.23$ and $0.26$\cm{, respectively}.

	Three controllers are tested on the same simulated plant at each mismatch and use the same iteration caps. Nominal MPC fixes $J=J_{\rm nom}$, oracle MPC receives $J^\star$, and BMPC uses $p_k(J)$. The oracle is a finite-iteration numerical reference. \cl{Nominal and oracle MPC are special cases of~\eqref{eq:scenario_objective} with one node at $J_{\rm nom}$ \cm{and $J^\star$, respectively}. Certainty-equivalent and fixed-prior ensemble MPC (Section~\ref{subsec:closed_loop}) \cm{use one node at $\mathbb E_k[J]$ and keep $p_k=p_0$, respectively}.} \sh{\rev{In the Julia benchmark, each controller receives its simulated plant density operator directly. Because $\hat\rho_k$ is the exact plant state, it depends on $J^\star$. The posterior $p_k$ conditions on $\mathcal D_k$ only and ignores this information, so the benchmark isolates coupling uncertainty in prediction.} \h{It is not an output-feedback implementation.}}
	
	\subsection{Measurement model and estimator calibration}
	\label{subsec:measurement_model}
	\sh{We first define the likelihood and then check that the posterior is calibrated.} \rev{At each measurement time, the simulator draws a fresh batch from the plant state without disturbing the trajectory. Each grid state $\rho_k^{(J)}$ follows the same applied inputs from $\rho_0$.} \fb{For} $t_k\in\mathcal T_{\rm meas}$, the data are $y_k=\mathbf n_k$, \cl{whose components $n_{k,b}$ are} the counts in the four basis outcomes $b\in\{00,01,10,11\}$. For each $J\in\mathcal G_J$, define $\pi_{k,b}(J)=\langle b|\rho_k^{(J)}|b\rangle$ and let $\boldsymbol\pi_k(J)$ collect these four probabilities. The sampling model is \cl{$\mathbf n_k\mid J\;\sim\operatorname{Multinomial}\bigl(N_{\rm shot},\boldsymbol\pi_k(J)\bigr)$}. The simulator samples at $J=J^\star$; the likelihood for a candidate $J$ satisfies $\ell_k(J)\propto\prod_b \pi_{k,b}(J)^{n_{k,b}}$. The grid, prior, schedule, and batch size $N_{\rm shot}$ are in Table~\ref{tab:numerical_settings}. The implementation floors probabilities at $10^{-14}$ before taking logarithms. Each trial thus consumes $16\times200=3200$ freshly prepared copies, each driven by the same control history up to its measurement time.
	
\begin{figure*}[!t]
\centering
\resultpanel{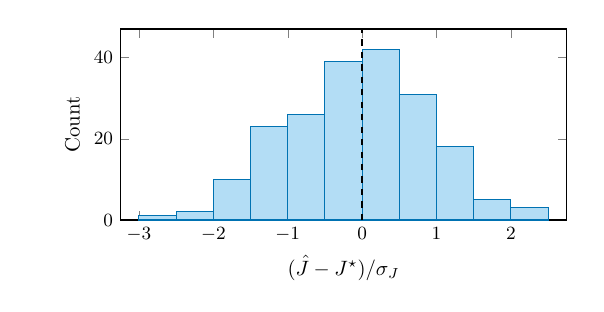}{(a) Estimator calibration}\hfill
\resultpanel{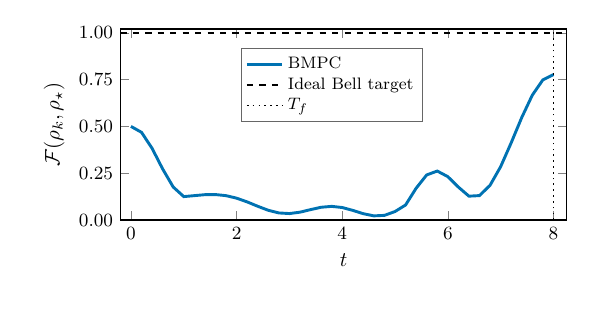}{(b) Representative fidelity}\hfill
\resultpanel{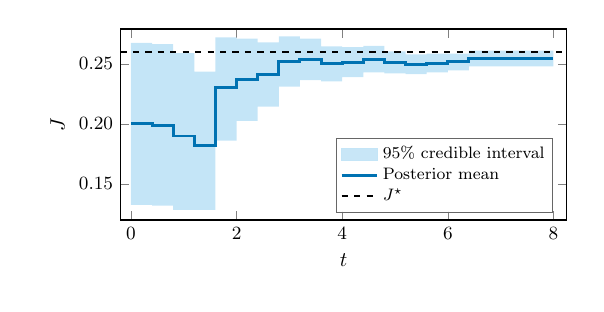}{(c) Coupling posterior}\par\smallskip
\resultpanel{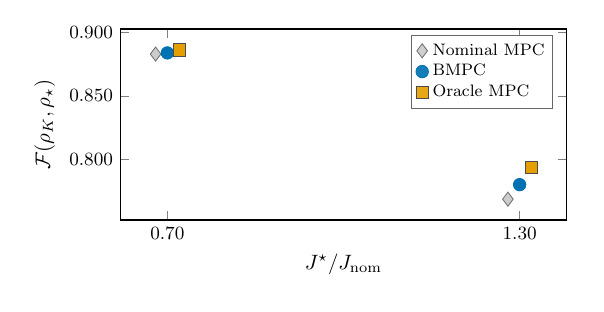}{(d) Terminal fidelity}\hfill
\resultpanel{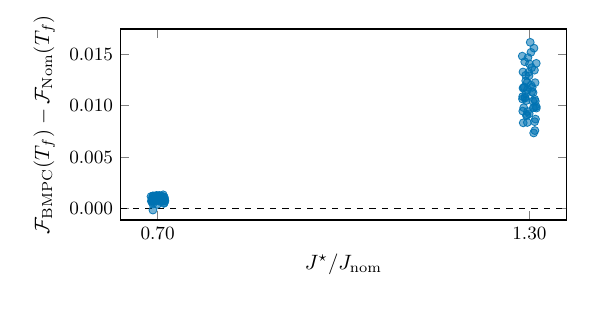}{(e) Gain over nominal MPC}\hfill
\resultpanel{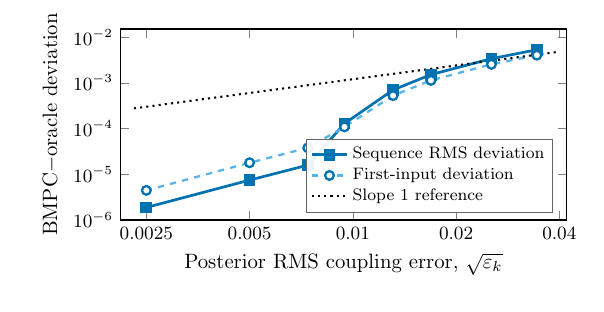}{(f) Fixed-state control deviation}
\caption{(a) Standardized posterior-mean errors, 200 calibration trials. (b,c) One demonstration run at $J^\star/J_{\rm nom}=1.30$: fidelity, and posterior mean with 95\% credible band. (d,e) 50 trials per mismatch; \clr{bootstrap 95\% intervals in (d) are smaller than the markers}. (f) Fixed-state control deviations; dotted line, slope one. }
\label{fig:numerical_diagnostics}
\end{figure*}

	\cl{Before closed-loop evaluation, we ran a 200-trial calibration study under the fixed open-loop reference pulse at $J^\star=0.23$ ($1.15J_{\rm nom}$). It gave bias} $-9.5\times10^{-5}$, root-mean-square error $3.02\times10^{-3}$, mean posterior standard deviation $3.20\times10^{-3}$, and 97.0\% empirical coverage of nominal 95\% credible intervals. The root-mean-square error agrees with the Cram\'er--Rao bound $3.21\times10^{-3}$ at this coupling within the Monte Carlo error of about $5\%$.  Figure~\ref{fig:numerical_diagnostics}(a) shows $(\hat J-J^\star)/\sigma_J$, where $\hat J$ and $\sigma_J$ are the final posterior mean and standard deviation\cm{, respectively}. This statistic has mean $-0.032$ and standard deviation $0.947$.
	
\subsection{Numerical implementation}
\label{subsec:implementation}
Each MPC subproblem is generally nonconvex. The Julia solver uses projected-gradient \nt{descent} on the corresponding objective. The discrete adjoint uses the Fr\'echet derivative $L_{\exp}(\clr{\bar A},E)$ of the \fb{matrix} exponential at $\clr{\bar A}$ in direction $E$:
\begin{equation*}
\exp\!\begin{bmatrix}\clr{\bar A}&E\\0&\clr{\bar A}\end{bmatrix}=\begin{bmatrix}e^{\clr{\bar A}}&L_{\exp}(\clr{\bar A},E)\\0&e^{\clr{\bar A}}\end{bmatrix}.
\end{equation*}
Here $\clr{\bar A}=\Delta t\,\mathcal L_{u,\theta}$ in matrix form, and $E$ is its directional perturbation. The step size starts at $0.40$ and is halved for at most ten backtracking trials\sh{. E}ach input is projected onto $\mathcal U$.  \rev{The grid posterior is compressed into equal-mass cells using conditional means\sh{. B}oundary weights are split as needed, as allowed in Corollary~\ref{cor:scenario_compression}.}  The first solve is warm-started from the reference pulse\cl{; later solves shift the preceding sequence.}

\subsection{Closed-loop benchmark}
\label{subsec:closed_loop}
\sh{To test whether learning the coupling pays off, we fix} two symmetric evaluation points at \cl{$J^\star/J_{\rm nom}\in\{0.70,1.30\}$}. Both true couplings lie inside the posterior grid\sh{. T}he grid, and hence the posterior, cannot represent couplings outside $[0.12,0.28]$. Fifty independent shot-noise realizations are simulated at each \cl{mismatch}. Figure~\ref{fig:numerical_diagnostics}(b,c) shows a separate demonstration run with the same settings, and (d,e) the trial results. Let $F_{\mathrm{Nom}}$, $F_{\mathrm{BMPC}}$, and $F_{\mathrm{Oracle}}$ denote \cm{the} terminal fidelities \clr{$\mathcal F(\rho_K,\rho_\star)$} \cm{of nominal MPC, BMPC and oracle MPC, respectively}, with $\overline F_{\mathrm{BMPC}}$ the trial mean. The recovered percentage of the oracle advantage $F_{\mathrm{Oracle}}-F_{\mathrm{Nom}}$ is
\begin{equation}
R_{\rm rec}=\frac{\overline F_{\mathrm{BMPC}}-F_{\mathrm{Nom}}}{F_{\mathrm{Oracle}}-F_{\mathrm{Nom}}}\times100\%.
\label{eq:recovery}
\end{equation}
\rev{Recovery fractions are calculated from unrounded fidelities\sh{. T}he displayed table is rounded separately.}

\begin{table}[t]
\centering
\caption{\fb{Main} Bell-state benchmark. $F_{\mathrm{BMPC}}$ is reported as mean $\pm$ sample standard deviation over 50 trials. Coverage is the fraction of final equal-tailed 95\% credible intervals containing $J^\star$. Bootstrap 95\% confidence intervals for $R_{\rm rec}$ are $[25.4,30.0]\%$ and $[42.8,47.5]\%$; Wilson 95\% intervals for coverage are $[76,94]\%$ and $[87,99]\%$\cm{, at $J^\star/J_{\rm nom}=0.70$ and $1.30$, respectively}. $F_{\mathrm{Nom}}$ and $F_{\mathrm{Oracle}}$ are single deterministic runs.}
\label{tab:twoqubit_mc}
\resizebox{\columnwidth}{!}{
	\begin{tabular}{cccccc}
		\toprule
		$J^\star/J_{\rm nom}$ & $F_{\mathrm{Nom}}$ & $F_{\mathrm{BMPC}}$ & $F_{\mathrm{Oracle}}$ & $R_{\rm rec}$ & Coverage \\
		\midrule
		0.70 & 0.8828 & $0.8837\pm0.0003$ & 0.8860 & 27.8\% & 88\% \\
		1.30 & 0.7690 & $0.7803\pm0.0022$ & 0.7942 & 45.1\% & 96\% \\
		\bottomrule
\end{tabular}}
\end{table}

Table~\ref{tab:twoqubit_mc} summarizes both \cl{mismatches}. BMPC improves on nominal MPC in 49/50 and 50/50 trials\cm{ at $J^\star/J_{\rm nom}=0.70$ and $1.30$, respectively}\sh{. The} mean gains \sh{are} $9.06\times10^{-4}$ (bootstrap 95\% interval $[8.29,9.79]\times10^{-4}$) and $1.14\times10^{-2}$ ($[1.08,1.20]\times10^{-2}$). At the low-coupling \cl{mismatch} the credible intervals undercover and the posterior root-mean-square error $3.8\times10^{-3}$ exceeds the mean posterior standard deviation $3.1\times10^{-3}$.

To separate posterior updating from averaging over couplings, we repeated the design with the posterior frozen at the prior (fixed-prior ensemble MPC, $S=3$). Because no data enter, this controller is deterministic. It recovers only $-7.0\%$ and $3.9\%$ of the oracle advantage (Table~\ref{tab:variants}). \auditrev{With three scenarios, the controller that updates its posterior achieves higher terminal fidelity at both tested mismatches. }

Table~\ref{tab:variants} also reports two further comparisons. Certainty-equivalent MPC~\citep{Mesbah2018Dual} uses the same posterior updates but a single scenario at the posterior mean ($S=1$). Its recovery fractions have bootstrap 95\% intervals $[30.2,34.9]\%$ and $[40.5,45.3]\%$\sh{. It} needs $1.7$~s per trial instead of $3.9$~s. Averaging over three posterior scenarios therefore brings no clear benefit here, consistent with Remark~\ref{rem:ce}. \auditrev{The nominal and oracle reference fidelities vary with the iteration cap. \cl{For example, at $J^\star/J_{\rm nom}=1.30$ nominal MPC alone reaches $0.824$ with 16 iterations, above BMPC with 4 ($0.780$)\sh{. A}ll \fb{MPC} comparisons \sh{therefore} use a common cap.} At both mismatches, BMPC recovery is higher with $16$ subsequent iterations than with $4$. }

\auditrev{The lower block of Table~\ref{tab:variants} lists three established non-learning designs. Open-loop GRAPE~\citep{Khaneja2005GRAPE} uses the nominal Lindblad model, and robust ensemble GRAPE~\citep{Chen2014SLC} minimizes the average cost over seven equal-mass prior scenarios. Smoothed min--max scenario MPC~\citep{Scokaert1998MinMax} maximizes a soft-min of the same scenario scores with temperature $\cl{\kappa}=2\times10^{-3}$. Each design exceeds BMPC with the iteration caps of Table~\ref{tab:numerical_settings} at $J^\star/J_{\rm nom}=1.30$. However, each falls below nominal MPC at $0.70$. Terminal fidelity decreases with $J$ over most of the prior support, so these designs plausibly \nt{favor} high couplings. Only the posterior-updating controllers improve on nominal MPC at both mismatches. \cl{We do not reimplement the methods of~\citet{Baker2025OpenGate,Blatz2024BayesPrep,Lee2024OpenMPC,Li2025RLfD}\sh{. They} address gate synthesis, many-body systems or two-level open systems, or need training episodes\clr{\sh{. The designs above} run on the same model and input bounds}.} }

\begin{table}[t]
\centering
\caption{Controller variants and baselines. Upper block: posterior-based controller variants, 50 trials per \cl{mismatch}; gains relative to nominal MPC with the same iteration cap. Lower block: non-learning baselines, single deterministic runs; gains relative to nominal MPC with the caps of Table~\ref{tab:numerical_settings}. $R_{\rm rec}$ as in~\eqref{eq:recovery}. $^\dagger$Offline full-horizon design with a 200-iteration cap, applied without feedback.}
\label{tab:variants}
\resizebox{\columnwidth}{!}{%
	\begin{tabular}{lcccrrrr}
		\toprule
		& & & & \multicolumn{2}{c}{$J^\star/J_{\rm nom}=0.70$} & \multicolumn{2}{c}{$J^\star/J_{\rm nom}=1.30$}\\
		\cmidrule(lr){5-6}\cmidrule(lr){7-8}
		Controller & $S$ & Update & Iter. & Gain & $R_{\rm rec}$ & Gain & $R_{\rm rec}$\\
		\midrule
		BMPC (Table~\ref{tab:twoqubit_mc}) & 3 & yes & 4 & $9.1\times10^{-4}$ & $27.8\%$ & $1.14\times10^{-2}$ & $45.1\%$\\
		Fixed-prior ensemble & 3 & no & 4 & $-2.3\times10^{-4}$ & $-7.0\%$ & $9.8\times10^{-4}$ & $3.9\%$\\
		\cl{Certainty equivalent~\citep{Mesbah2018Dual}} & 1 & yes & 4 & $1.07\times10^{-3}$ & $32.7\%$ & $1.08\times10^{-2}$ & $42.8\%$\\
		BMPC & 3 & yes & 8 & $2.31\times10^{-3}$ & $36.1\%$ & $1.88\times10^{-2}$ & $45.0\%$\\
		BMPC & 3 & yes & 16 & $4.60\times10^{-3}$ & $43.4\%$ & $3.33\times10^{-2}$ & $53.1\%$\\
		\midrule
		\cl{Open-loop GRAPE~\citep{Khaneja2005GRAPE}} & 1 & no & $200^\dagger$ & $-7.2\times10^{-3}$ & $-220.6\%$ & $1.33\times10^{-2}$ & $52.8\%$\\
		\cl{Robust ensemble GRAPE~\citep{Chen2014SLC}} & 7 & no & $200^\dagger$ & $-8.3\times10^{-3}$ & $-252.9\%$ & $1.84\times10^{-2}$ & $73.0\%$\\
		\cl{Smoothed min--max MPC~\citep{Scokaert1998MinMax}} & 7 & no & 4 & $-3.5\times10^{-3}$ & $-107.2\%$ & $2.30\times10^{-2}$ & $91.1\%$\\
		\bottomrule
\end{tabular}}
\end{table}

\paragraph{Computational cost}
\fb{The complete 40-step BMPC trajectory requires $3.95\pm0.18$~s per trial at $J^\star/J_{\rm nom}=0.70$ and $3.83\pm0.15$~s at $1.30$, including posterior updates and all receding-horizon solves.  These are offline trajectory timings from the Julia implementation, not hardware control-loop latencies.}

\subsection{Posterior width and control-deviation diagnostic}
\label{subsec:fixed_state_diagnostic}
\cl{To illustrate how the control deviation depends on posterior error, we fix the state and the warm start at $t_k=4$ with $J^\star/J_{\rm nom}=1.30$. The state is obtained by applying the reference-pulse prefix to the true plant.} We vary the width of Gaussian weights centered at $J^\star$ before truncation to the grid, using $S=5$ scenarios and at most 24 solver iterations. The horizontal axis is the posterior root-mean-square (RMS) coupling error $\sqrt{\varepsilon_k}$. The first-input deviation is the Euclidean distance \cl{between the computed BMPC and oracle inputs. The sequence RMS deviation divides} their sequence distance by $\sqrt{mN_k}$ ($m=2$). As $\sqrt{\varepsilon_k}$ decreases from $3.44\times10^{-2}$ to $2.50\times10^{-3}$, the first-input deviation decreases from $4.03\times10^{-3}$ to $4.45\times10^{-6}$\sh{. The} sequence RMS deviation \sh{decreases} from $5.30\times10^{-3}$ to $1.88\times10^{-6}$. \auditrev{Across these eight widths, the fitted log--log slopes are $2.8$ for the first-input deviation and $3.4$ for the sequence deviation (Fig.~\ref{fig:numerical_diagnostics}(f)).} Truncation to the grid biases the widest posteriors (mean $0.2398$ at nominal width $0.04$). At this state, the finite-difference Hessian of $\mathcal J_k^{\mathrm O}$ at the computed oracle sequence has minimum eigenvalue  $-1.3\times10^{-2}$. \h{The stationarity residuals} of both computed sequences \cl{lie between $3.2\times10^{-2}$ and $3.5\times10^{-2}$}. \auditrev{The estimated negative eigenvalue is evidence against strong convexity near the computed oracle iterate. The deviations and fitted slopes describe nonstationary iterates from a common warm start.} \deeprev{\sh{F}ig.~\ref{fig:numerical_diagnostics}(f) is \sh{thus} a diagnostic trend, not a validation of Theorem~\ref{thm:bmpc_oracle} or Proposition~\ref{prop:solver_residual}.}

\section{Discussion}
\label{sec:discussion}

\begin{revision}
\deeprev{The results separate three effects that are often conflated in uncertainty-aware MPC: learning the uncertain coupling, averaging over posterior scenarios, and robustifying against a fixed uncertainty set.} \clr{\h{In this benchmark, learning dominates. The robust non-learning designs trade gains at $+30\%$ for losses at $-30\%$.} The global bound is conservative early in the horizon: in the high-coupling run, $2a_k\sqrt{\varepsilon_k}$ is $1.11$ at $t_k=0$ and $0.09$ at $t_k=4$. \h{Hardware studies must add state estimation, repeated preparation and latency\sh{. L}arger systems will need reduced-order propagation.}}
\end{revision}

\section{\texorpdfstring{\cl{Conclusions}}{Conclusions}}
\label{sec:conclusions}
\ts{\h{We developed} BMPC for fixed-deadline two-qubit Bell-state preparation under Lindblad decoherence and uncertain exchange coupling. It combines multinomial updates of the coupling posterior with scenario-based MPC on exact Lindblad propagation.} \clr{A finite-time sensitivity bound for parameter-affine Hamiltonian uncertainty under Lindblad dynamics yields a same-state suboptimality bound relative to the known-coupling optimum\sh{. It also} bounds the scenario-compression loss. Under local regularity, posterior error and solver stationarity also bound the deviation from a local known-coupling sequence. \h{In simulation, most of the gain came from learning the coupling, not from averaging over scenarios.}} \cl{The} code \cl{supporting the findings} \clr{is} available at \url{https://thanana.github.io/Bell-state.html}. \auditrev{The \fb{main} benchmark uses master random seed 20260920\sh{. T}he archive's README maps each table and figure to its output file.}

\footnotesize\setlength{\bibsep}{0pt plus 0.3pt}

\end{document}